\documentclass[conference,compsoc]{IEEEtran}
\usepackage{amsmath,amssymb}
\usepackage{booktabs}
\usepackage{graphicx}
\usepackage{algorithm}
\usepackage{algpseudocode}
\usepackage{tikz}
\usetikzlibrary{arrows.meta,positioning,fit,backgrounds}
\usepackage{xcolor}
\usepackage{balance}
\usepackage{pifont}

\newtheorem{theorem}{Theorem}
\newtheorem{lemma}{Lemma}
\newtheorem{proposition}{Proposition}
\newtheorem{corollary}{Corollary}
\newtheorem{definition}{Definition}

\begin{document}

\title{The Price of Hiding the Route: Lower Bounds and Mechanisms\\ for Routing Privacy in Mixture-of-Experts Inference}

%\author{
%\IEEEauthorblockN{Anonymous Author(s)}
%\IEEEauthorblockA{Submission under double-blind review}
%}

\author{
Zhongjiang Yao\textsuperscript{2},
Shuangshuang Liang\textsuperscript{3},
Chun Yang \textsuperscript{1}\thanks{Corresponding author. Email: yangchun@iie.ac.cn.},

\\[6pt]
\textsuperscript{1} Institute of Information Engineering, Chinese Academy of Sciences\\
\textsuperscript{2} King's College London,UK\\
\textsuperscript{3}Independent Researcher,Beijing,China
}

\maketitle

\begin{abstract}
Mixture-of-Experts (MoE) language models route each token to a content-dependent subset of experts,
and which experts execute is observable through batch interference, cache and timing side channels,
and network timing. We ask what it costs to hide this signal. The leakage is real: from the first 32
tokens of a real WildChat prompt, the experts OLMoE executes reveal the user's nationality (69\%) and
whether the prompt contains sensitive content (79\%), and separate medical and coding requests from
general ones (99\%); the routing of generated tokens leaks the prompt's attributes almost as much, and
the leakage survives noisy, single-layer, and identity-free observation. Perturbing the routing
decision cannot remove it, because the attacker's signal is the model's computation: noise costing
30\% of the loss removes at most a few points. Executing decoy experts whose outputs are discarded
leaves the model's output exactly unchanged, but we prove it must be done almost completely: any
mechanism whose executed set contains the real experts reveals some single-expert routing change with
advantage at least $1-(\bar m-k)/(E-k)$, where $\bar m$ of $E$ experts are executed, and two requests
whose routing differs at $s$ decisions with $1-q^s$ for coverage $q$; uniform decoys attain both
bounds. Full coverage reduces every attacker to chance on every task, model, and seed we test; in
vLLM it costs 1.3--1.7$\times$ per decoding step for models with 32--64 experts but 2.6--5.0$\times$
with 128 experts and 2.8--5.8$\times$ with 256, and 2.8--16$\times$ for prefill. The one cheap regime is
aggregation: an observer of load summed over a batch of $B$ users from the same population cannot
exceed accuracy $(1+p_B)/2$, where $p_B$ is the largest point mass of $\mathrm{Bin}(B{-}1,\pi)$, for
any attribute, model, and attacker. Against a repeatable adversary, every trace mechanism reduces to its induced expert partition, and no
partition---chosen post hoc, learned during training, or enforced by batch load alignment---hides a
strongly routed attribute below full-coverage cost. Hiding the route is therefore fundamentally
expensive, and full coverage the only mechanism that reaches chance.
\end{abstract}

% ============================================================
\section{Introduction}
% ============================================================

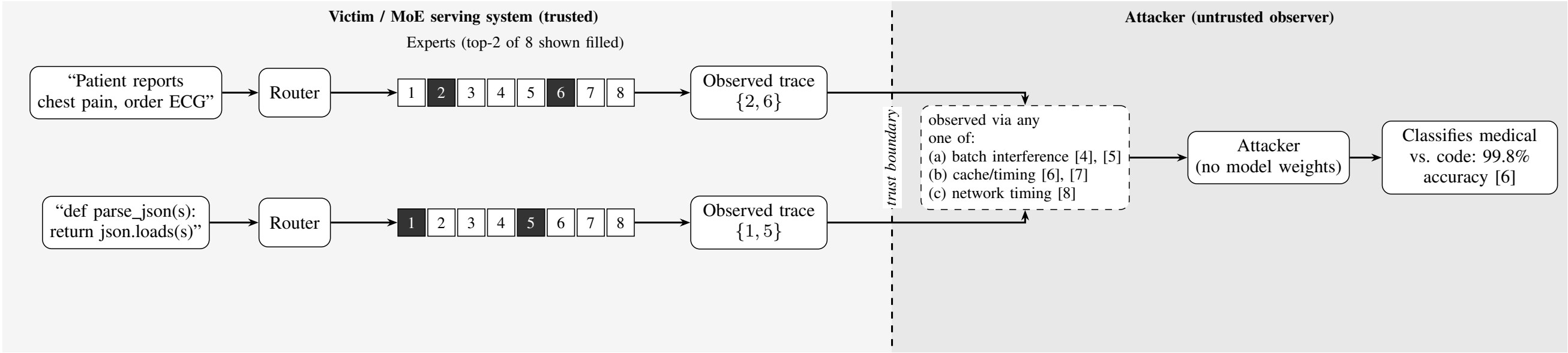
\begin{figure*}[t]
\centering
\resizebox{0.98\textwidth}{!}{
\begin{tikzpicture}[
  box/.style={draw, rounded corners, minimum height=0.75cm, minimum width=2.3cm, align=center, font=\footnotesize, fill=white},
  gatebox/.style={draw, rounded corners, minimum height=0.75cm, minimum width=1.1cm, align=center, font=\footnotesize, fill=white},
  eoff/.style={draw, minimum size=0.42cm, font=\scriptsize, fill=white},
  eon/.style={draw, fill=black!80, text=white, minimum size=0.42cm, font=\scriptsize},
  arr/.style={-{Stealth[length=1.6mm]}, thick},
]

\begin{scope}[on background layer]
\fill[black!4] (-1.9,-0.6) rectangle (11.8,4.8);
\fill[black!9] (11.8,-0.6) rectangle (22.2,4.8);
\end{scope}

% ---- Row 1: medical prompt (experts 2 and 6 active) ----
\node[box] (m_in) at (0,3.4) {``Patient reports\\chest pain, order ECG''};
\node[gatebox] (m_gate) at (2.6,3.4) {Router};
\node[eoff] (m1) at (4.4,3.4)  {1};
\node[eon]  (m2) at (4.86,3.4) {2};
\node[eoff] (m3) at (5.32,3.4) {3};
\node[eoff] (m4) at (5.78,3.4) {4};
\node[eoff] (m5) at (6.24,3.4) {5};
\node[eon]  (m6) at (6.70,3.4) {6};
\node[eoff] (m7) at (7.16,3.4) {7};
\node[eoff] (m8) at (7.62,3.4) {8};
\node[box, minimum width=2.1cm] (m_trace) at (9.75,3.4) {Observed trace\\$\{2,6\}$};
\draw[arr] (m_in) -- (m_gate);
\draw[arr] (m_gate) -- (m1);
\draw[arr] (m8.east) -- (m_trace.west);
\node[font=\scriptsize] at (6.0,4.15) {Experts (top-2 of 8 shown filled)};

% ---- Row 2: code prompt (experts 1 and 5 active) ----
\node[box] (c_in) at (0,1.4) {``def parse\_json(s):\\return json.loads(s)''};
\node[gatebox] (c_gate) at (2.6,1.4) {Router};
\node[eon]  (c1) at (4.4,1.4)  {1};
\node[eoff] (c2) at (4.86,1.4) {2};
\node[eoff] (c3) at (5.32,1.4) {3};
\node[eoff] (c4) at (5.78,1.4) {4};
\node[eon]  (c5) at (6.24,1.4) {5};
\node[eoff] (c6) at (6.70,1.4) {6};
\node[eoff] (c7) at (7.16,1.4) {7};
\node[eoff] (c8) at (7.62,1.4) {8};
\node[box, minimum width=2.1cm] (c_trace) at (9.75,1.4) {Observed trace\\$\{1,5\}$};
\draw[arr] (c_in) -- (c_gate);
\draw[arr] (c_gate) -- (c1);
\draw[arr] (c8.east) -- (c_trace.west);

% ---- Trust boundary, clear of all boxes and arrows ----
\draw[dashed, thick] (11.8,-0.5) -- (11.8,4.7);
\node[font=\scriptsize\itshape, rotate=90, fill=white, inner sep=1pt] at (11.8,2.4) {trust boundary};

% ---- Channel crossing box, fully inside the attacker zone ----
\node[box, dashed, minimum width=2.9cm, minimum height=1.6cm, align=left, font=\scriptsize] (chan) at (13.85,2.4)
  {observed via any\\one of:\\(a) batch interference \cite{hayes2024buffer,yona2024stealing}\\(b) cache/timing \cite{moecho2025,gatebleed2025}\\(c) network timing \cite{carlini2024remote}};

\node[box, minimum width=2.3cm] (attacker) at (17.6,2.4) {Attacker\\(no model weights)};
\node[box, minimum width=2.7cm] (out) at (20.7,2.4) {Classifies medical\\vs.\ code: 99.8\%\\accuracy \cite{moecho2025}};

\draw[arr] (m_trace.east) -| (chan.north);
\draw[arr] (c_trace.east) -| (chan.south);
\draw[arr] (chan) -- (attacker);
\draw[arr] (attacker) -- (out);

\node[font=\bfseries\scriptsize] at (5.2,4.55) {Victim / MoE serving system (trusted)};
\node[font=\bfseries\scriptsize] at (17.0,4.55) {Attacker (untrusted observer)};
\end{tikzpicture}
}
\caption{Coarse attributes leak through MoE routing, as a single trust-boundary crossing: two prompts
from different domains activate different expert subsets (illustrative), whose trace reaches an
untrusted observer through one of three demonstrated channels and distinguishes the domains without
model weights or prompt text. The cited 99.8\% is MoEcho's reported result for an analogous attack,
not reproduced here.}
\label{fig:threat}
\end{figure*}

Mixture-of-Experts models route each token through a few of many experts
\cite{shazeer2017outrageously,jacobs1991adaptive,fedus2022switch}, and the routing decision is
computed from the content a user wants to keep private. Which experts execute is observable to a
co-tenant through batch interference \cite{hayes2024buffer,yona2024stealing}, through cache, memory,
and timing side channels \cite{moecho2025,gatebleed2025}, and through network timing
\cite{carlini2024remote} (Figure~\ref{fig:threat}). Prior work shows that a routing trace can
reconstruct up to 91\% of a prompt's tokens \cite{nuriyev2026expert} and reveal sensitive
attributes \cite{moecho2025}. Hiding routing cryptographically costs the overhead of private
inference \cite{cryptomoe2025}. We ask whether this leakage can be removed cheaply and without
changing the model's output.

The leakage is real for real users. On prompts from WildChat \cite{zhao2024wildchat}, the experts
executed by OLMoE \cite{muennighoff2024olmoe} for the first 32 tokens reveal the user's nationality
(69.2\% accuracy, chance 50\%) and whether the prompt contains sensitive content as judged by a
moderation model (79.4\%); medical and coding requests are separated from general ones with 99\%. The
routing of the model's own continuation leaks the prompt's attributes almost as much, and an observer
who misses half of all activations, sees one layer, or sees only per-expert load without expert
identities still learns most of it.

Perturbing the routing decision cannot remove this leakage, because the decision is both the
attacker's signal and the model's only mechanism for allocating computation. Per-decision noise
exhausts a differential-privacy budget within a few hundred tokens, and noise that costs 30\% of the
model's loss lowers attacker accuracy by at most a few points, on coarse attributes as much as on
fine-grained ones.

What can be changed without touching the model is what executes. Each layer runs its $k$ real experts
plus decoy experts whose outputs are discarded, so the output is exactly unchanged and the execution
trace, which is what a side channel measures, becomes a superset of the real one. The question is how
much must be executed. We prove that the answer is almost everything: no mechanism of this kind, however
randomized or input-dependent, can hide a single-expert routing change better than its coverage of the
non-real experts allows, and across a request the leakage compounds to $1-q^s$. Full coverage is
therefore not one design among many but the only one that protects attributes, and we measure its
cost in vLLM: modest for models with 32--64 experts, 2.6--5.8$\times$ per decoding step and up to
16$\times$ for prefill at 128--256 experts, as the bound predicts. The one regime
where protection is cheap is aggregation: if an observer cannot attribute load to a request, a batch
of $B$ users from the same population caps any attacker's accuracy at $(1+p_B)/2$, about
$0.5+0.4/\sqrt{B}$, independently of the attribute and the model.

Along the way, we show what goes wrong with cheaper randomness. Decoys drawn fresh per query are
exposed by repetition; decoys keyed on the token prefix expose the shared history of a conversation;
keying on a hash of the whole input is sound for prefill. During decoding no keying scheme is both
stable under regeneration and independent across attempts, and static expert grouping, which is
stable under repetition, protects attributes of generated text only when it executes every expert.

\textbf{Contributions.}
\begin{itemize}
\item \emph{Leakage.} We measure routing leakage of real sensitive attributes on real prompts and on
generated text, on open-weight MoE models, under full, noisy, partial, identity-free, and
batch-aggregated observation.
\item \emph{Lower bounds.} We prove that hiding a single-expert routing change up to advantage
$\epsilon$ requires executing at least $k + (1-\epsilon)(E-k)$ experts per decision, that the
leakage compounds to $1-q^s$ over a request, and that uniform decoys attain both bounds; perturbing
the routing decision instead fails.
\item \emph{The design space is a partition.} We prove that against a repeatable adversary every trace
mechanism reduces to its induced expert partition, and show empirically that no partition---chosen post
hoc, learned during training, or enforced by batch load alignment---hides a strongly routed attribute
below full-coverage cost. The one cheap regime is batch aggregation: observers of batch-summed load are
bounded by a distribution-free $(1+p_B)/2$, which every measured attack respects.
\item \emph{Mechanisms and cost.} We give execution-based mechanisms for prefill and decoding, show
which keyings fail under repeated, prefix-sharing, and cross-turn queries, and measure their cost in
vLLM on four open-weight models with up to 256 experts, including expert parallelism.
\end{itemize}

% ============================================================
\section{Background and Threat Model}
% ============================================================

\textbf{MoE routing.} In each layer of a decoder-only Transformer, a gate scores $E$ experts per
token, the $k$ highest are executed, and their outputs are combined by a softmax-weighted sum
\cite{shazeer2017outrageously,fedus2022switch}. The routing trace of a request is the set of executed
experts $R_{l,t}$ for every layer $l$ and position $t$.

\textbf{Adversary.} The adversary observes which experts execute for a victim's request, but has no
access to model weights and does not control other tenants' batches. This matches side channels on
co-located hardware \cite{moecho2025,gatebleed2025} and is weaker than the batch-control setting of
\cite{yona2024stealing}. We consider a \emph{single-shot} adversary; a \emph{repeated-query}
adversary who can cause the same input to be processed again; a \emph{cross-query} adversary who
compares related inputs, such as successive turns of a conversation that share their history; and an
adaptive adversary who drives a $T$-turn conversation. Attackers are \emph{adaptive}, i.e.\ trained
on traces produced under the defense; \emph{naive} attackers trained on undefended traces overstate
every defense we test.

\textbf{Goal.} The defender wants the adversary's accuracy on a protected attribute, or on the token
sequence, to be near chance, while changing the model's next-token loss as little as possible. For
mechanisms that leave the loss unchanged, the cost is extra computation.

% ============================================================
\section{Why Perturbing Functional Routing Fails}
\label{sec:fail}
% ============================================================

\textbf{Per-decision noise.}
\label{sec:dp}
If each (layer, token) decision is a $\rho_0$-zCDP release \cite{bun2016concentrated}, $N = LT$
decisions compose to $\rho = N\rho_0$ and $\epsilon = \rho + 2\sqrt{\rho\ln(1/\delta)}$. With $L{=}24$
layers (as in Mixtral and DeepSeek-V3) and $\delta{=}10^{-5}$, even $\rho_0{=}10^{-4}$ gives
$\epsilon \approx 20$ at $T{=}2000$ tokens and $\epsilon \approx 49$ at $T{=}8000$; holding
$\epsilon \le 8$ at $T{=}2000$ requires Gaussian noise of about 151 times the gate-logit sensitivity,
i.e.\ random routing.

\textbf{Tolerable noise does not protect.}
\label{sec:attr}
Noise weak enough for the model to tolerate barely moves an attacker, on coarse attributes as much as
on fine-grained ones. On the open-weight models of Section~\ref{sec:eval}, Gaussian noise on the
router logits that raises the loss by 28--33\% lowers attribute accuracy on real prompts by at most 4
points (Table~\ref{tab:ow-attr}) and on four book-text attributes by 0.2--9.1 points
(Table~\ref{tab:ow-book}), with no ordering by how separable or how coarse the attribute is. The
heuristic that concept-level targets are easier to protect than token-level reconstruction
therefore does not hold.

\textbf{Other perturbation geometries.} Appendix~\ref{app:perturb} reports the remaining perturbations
on small trained models. Sharing one routing decision across blocks of tokens costs 69.6\% of the loss
at the smallest block; temporally correlated noise is no better than independent noise; noise
targeted at proper-noun positions is no cheaper than uniform noise and reveals its own targets to an
attacker who repeats a query six times (99.7\% accuracy); and on a fixed-router proxy, replacing 20\%
of routing decisions with random ones still lets a decoder recover 74.5--82.9\% of tokens.

% ============================================================
\section{The Cost of Hiding What Executes}
\label{sec:mech}
% ============================================================

\subsection{Execution-based privatization}

\begin{figure*}[t]
\centering
\resizebox{0.92\textwidth}{!}{
\begin{tikzpicture}[
  box/.style={draw, rounded corners, minimum height=0.8cm, minimum width=2.3cm, align=center, font=\scriptsize},
  disc/.style={draw, dashed, rounded corners, minimum height=0.8cm, minimum width=2.3cm, align=center, font=\scriptsize},
  arr/.style={-{Stealth[length=1.8mm]}, thick}
]
\node[font=\bfseries\small] at (0,6.3) {Prefill phase};
\node[box] (input) at (0,4) {Prefill input\\$H_t$ (whole prompt)};
\node[box] (gate)  at (3.3,4) {Gate\\$z=g(h)$};
\node[box] (real)  at (7.0,5.3) {Real top-$k$\ $R$\\(used in output)};
\node[disc] (decoy) at (7.0,2.7) {Decoy select\\SHA-256(input)};
\node[box] (out)   at (10.6,5.3) {Output $y$};
\node[box] (obs1)  at (10.6,2.7) {Executed \& observed\\$O=R\cup D$};

\draw[arr] (input) -- (gate);
\draw[arr] (gate) -- (real);
\draw[arr] (gate) -- (decoy);
\draw[arr] (real) -- (out);
\draw[arr] (real.east) .. controls +(0.8,0) and +(-0.8,0.6) .. (obs1.north west);
\draw[arr] (decoy) -- (obs1);

\node[font=\bfseries\small] at (0,0.6) {Decode phase};
\node[box] (dinput) at (0,-1.7) {Decode step\\token $i$};
\node[box] (dgate)  at (3.3,-1.7) {Gate\\$z=g(h_i)$};
\node[box] (dreal)  at (7.0,-1.7) {Real expert\\$e\in R$};
\node[box] (dout)   at (10.6,-0.4) {Output\\(real only)};
\node[box] (dobs)   at (10.6,-3.0) {Executed \& observed\\group $B_{\beta(e)}$ (static)};

\draw[arr] (dinput) -- (dgate);
\draw[arr] (dgate) -- (dreal);
\draw[arr] (dreal.east) .. controls +(0.8,0) and +(-0.8,0.4) .. (dout.west);
\draw[arr] (dreal.east) .. controls +(0.8,0) and +(-0.8,-0.4) .. (dobs.west);

\draw[dotted] (-1.5,1.6) -- (12,1.6);
\end{tikzpicture}
}
\caption{Observable-trace privatization in both inference phases. Only the real experts feed the
output, so the model's output is unchanged; the decoys (prefill, keyed on a hash of the whole input,
Section~\ref{sec:prefix-fix}) or the other members of each touched static group (decode,
Section~\ref{sec:conversation}) are physically executed, so the execution trace an observer measures
is $O$.}
\label{fig:pipeline}
\end{figure*}
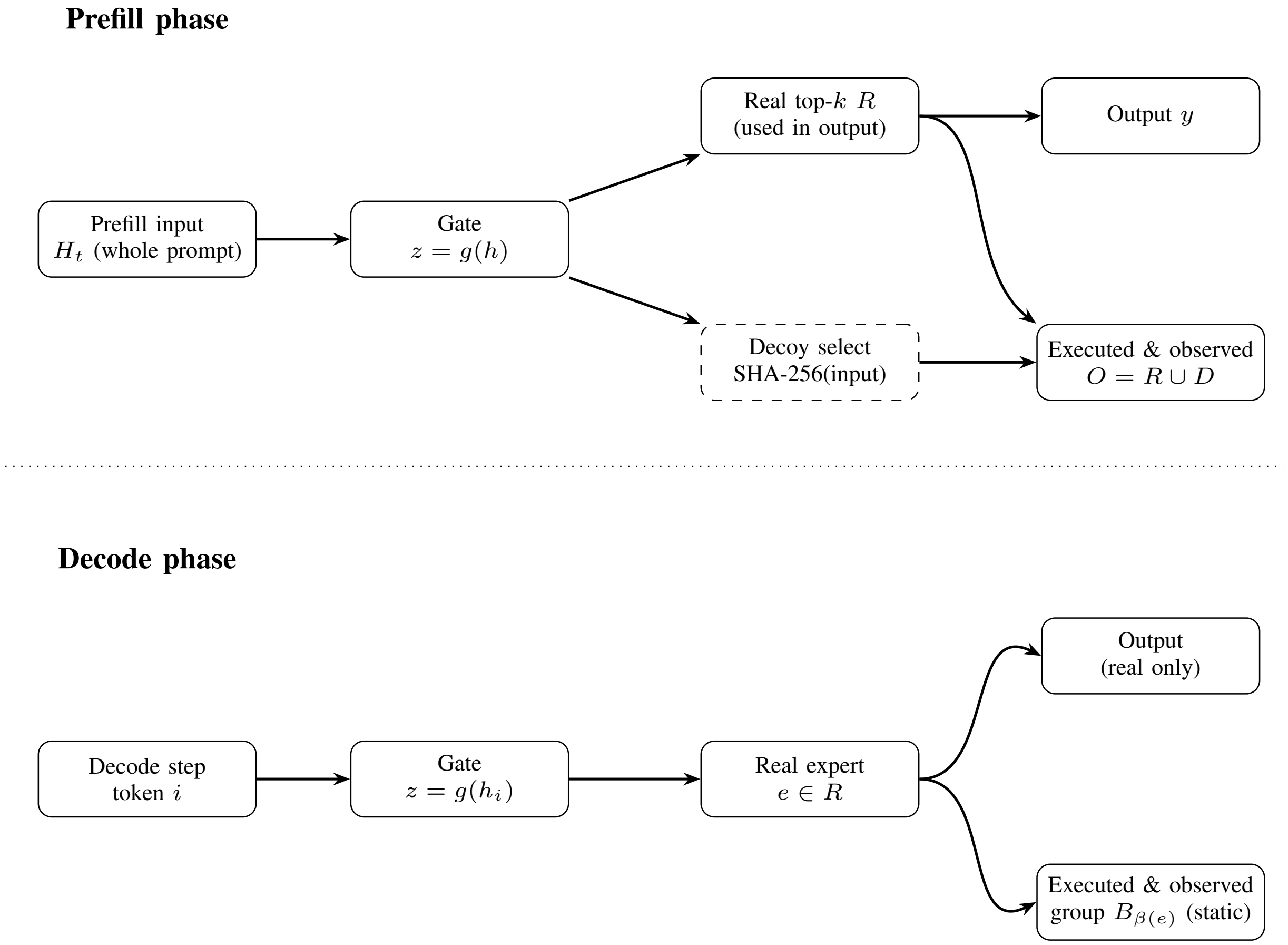

Algorithm~\ref{alg:decoy} leaves the routing decision $R$ unmodified and, in each layer, also
executes $n_{\text{dummy}}$ decoy experts $D$ from the remaining $E-k$, discarding their outputs. The
model's output is that of the undefended model, so the loss is unchanged; the observer sees
$O = R \cup D$ of size $m = k + n_{\text{dummy}}$; and because decoys are really executed, the
execution trace an attacker measures is $O$. The cost is the extra execution, at most the ratio
$m/k$ (Section~\ref{sec:cost}). Figure~\ref{fig:pipeline} shows both inference phases. The rest of
this section asks how large $O$ must be (Section~\ref{sec:lower}), how its randomness must be chosen
when it is not the full pool (Section~\ref{sec:prefix-fix}), and what changes in decoding
(Section~\ref{sec:conversation}).

\begin{algorithm}[t]
\caption{Decoy execution (prefill)}
\label{alg:decoy}
\begin{algorithmic}[1]
\Require hidden state $h$, gate $g$, experts $E_1..E_{|E|}$, $n_{\text{dummy}}$, key material $\kappa$
\State $z \gets g(h)$;\ \ $R \gets \text{TopK}(z, k)$ \Comment{real routing, unmodified}
\State $D \gets \textsc{SelectDecoys}(\kappa, n_{\text{dummy}}, \text{exclude}=R)$
\State execute $E_i(h)$ for all $i \in R \cup D$ \Comment{decoys run, outputs discarded}
\State \Return $y = \sum_{i \in R} \text{softmax}(z)_i \cdot E_i(h)$
\end{algorithmic}
\end{algorithm}

\subsection{No cheap mechanism exists}
\label{sec:lower}

Appendix~\ref{app:proof} formalizes the setting: the adversary observes, for each decision, the set
$O$ of executed experts, which always contains the real set $R$. For \emph{any} mechanism, whether
randomized, input-dependent, or of variable size, some single-expert change of the routing is
distinguishable with advantage at least
\begin{equation}
1 - \frac{\bar m - k}{E-k}, \label{eq:coverage}
\end{equation}
where $\bar m$ is the expected number of experts it executes (Theorem~\ref{thm:coverage}): if expert
$b$ replaces a real expert, then $b \notin O$ is impossible under the second input, and some $b$
must be missing from $O$ often unless $O$ covers nearly everything. Uniform decoys meet this bound with
equality. Hiding single-expert changes up to advantage $\epsilon$ therefore requires executing at
least $k + (1-\epsilon)(E-k)$ experts, i.e.\ $\epsilon + (1-\epsilon)E/k$ times the undefended expert
work (Corollary~\ref{cor:cost}): $7.3\times$ for OLMoE, $14.5\times$ for Qwen3-30B-A3B, and $28.9\times$
for DeepSeek-V3 at $\epsilon{=}0.1$. The bound compounds over a request: if two inputs' routing
differs at $s$ decisions, independent per-decision mechanisms leak at least $1-\prod_i \Pr[b_i \in
O_i]$, which for uniform decoys of coverage $q = (m-k)/(E-k)$ is exactly $1 - q^s$
(Theorem~\ref{thm:request}). A 32-token request on OLMoE has 512 decisions, so an attribute that
changes ten of them needs $q \ge 0.989$ to keep the advantage below 0.1.

\textbf{Matching upper bound.} For uniform decoys keyed on the whole input, an adaptive adversary's
advantage is at most $\sum_i (1-(1-\delta)^{|S_i|})$ plus negligible terms, where $S_i$ are the
decisions in which its $i$-th distinct query pair differs and $\delta = 1 -
\binom{E-k-r}{m-k-r}/\binom{E-k}{m-k}$ for pairs differing in $r$ experts
(Theorem~\ref{thm:ind}); repetition adds nothing (Theorem~\ref{thm:rep}), $\delta = 0$ at full
coverage, and among fixed-size mechanisms uniform decoys are minimax-optimal for every $r$
(Proposition~\ref{prop:minimax}). Under expert-level observation, protection therefore costs
essentially full execution, and its price grows linearly with $E/k$.

\textbf{The cheap regime: aggregation.} The bound assumes the observer can attribute executed
experts to a request. Suppose instead it sees only a permutation-invariant function, such as the sum,
of the traces of a batch of $B$ requests, the victim's and $B{-}1$ others drawn independently from the
same population, in which the attribute has prior $\pi$. Given the number of attribute-positive
requests in the batch, the batch's traces are exchangeable and their distribution no longer depends
on which request is the victim, so the observer can learn at most that number. Hence any attacker's
advantage is at most the largest point mass $p_B$ of $\mathrm{Bin}(B{-}1, \pi)$, and its accuracy on a
balanced attribute at most $(1+p_B)/2$: 68.8\%, 59.8\%, and 55.0\% for $B = 4, 16, 64$ at
$\pi{=}1/2$, about $0.5 + 0.4/\sqrt{B}$ in general (Theorem~\ref{thm:batch}). The bound holds for any
attribute, model, load distribution, and attacker. An attacker who injects $c$ of the other
requests degrades it gracefully: whatever it injects, the bound becomes that of a batch of $B-c$
(Corollary~\ref{cor:inject}), so dilution is only as strong as the number of honest co-batched
requests, and isolating the victim ($c = B-1$) removes it \cite{yona2024stealing}.

\subsection{When coverage is partial: keying the randomness}
\label{sec:prefix-fix}
\label{sec:naive-decoy}

A deployment that cannot afford full coverage falls back to partial coverage, whose randomness must be
chosen carefully. By Theorem~\ref{thm:partition}, \emph{fresh} decoys collapse under repetition: an
attacker who reprocesses an input six times and keeps the always-present experts recovers $R$ with
96.0\% precision on the 8-expert model and 99.9\% on OLMoE. Keying the decoys by a PRF makes the
mechanism deterministic and repetition-invariant (precision drops to the chance floor $k/m{=}40\%$),
but \emph{prefix} keying $\mathrm{PRF}_\kappa(x_{1..t}\Vert l\Vert t)$ gives two inputs that share a
prefix byte-identical traces there---so a cross-turn attacker isolates the routing of new content.
\emph{Whole-input} keying $\mathrm{PRF}_\kappa(h(x)\Vert l\Vert t)$ removes both: any change reseeds every
decoy set (shared-prefix agreement $100\%\to8.7\%$) while repetition stays at the floor, and in prefill
the whole prompt is known so it is implementable. The loss is unchanged throughout.

\begin{table}[t]
\centering
\caption{Prefix keying leaks shared conversation history; whole-input keying does not, without
reopening the repeated-query attack (8-expert model, $n_{\text{dummy}}{=}3$).}
\label{tab:fix}
\small
\setlength{\tabcolsep}{4pt}\begin{tabular}{lrr}
\toprule
Property & Prefix-keyed & Whole-input-hash \\
\midrule
Repeated-query precision & 40.0\% (chance) & 40.0\% (chance) \\
Shared-prefix agreement & 100\% & 8.7\% \\
Change in loss & 0 & 0 \\
\bottomrule
\end{tabular}

\end{table}

\subsection{Decoding}
\label{sec:conversation}

In an interactive service the adversary observes every turn and may choose the next one adaptively.
We therefore require, for two candidate secrets $s_0, s_1$ and the cumulative trace $O_{1:T}$ of an
adaptively driven $T$-turn conversation, that
$|\Pr[\mathcal{A}(O_{1:T}^{s_0}){=}1] - \Pr[\mathcal{A}(O_{1:T}^{s_1}){=}1]| \le \epsilon$.
During decoding, future tokens are unknown when decoys are chosen, so a content-based key reduces to
the prefix key: two sampled decodes of one prompt share decoys until their text first differs. A key
drawn fresh per request decorrelates them (trace agreement 1.3\%), but then a greedily decoded request
repeated $T$ times has a stable real set and independent decoys, and intersecting the observations
recovers $R$ with expected precision $k/(k+(E-k)p^T)$, $p = n_{\text{dummy}}/(E-k)$
(Proposition~\ref{prop:decode}), which tends to one. No keying scheme is both stable under
regeneration and independent across attempts.

\emph{Static grouping} avoids keys altogether: partition the experts once into groups of size $g$ and
execute every member of every group that contains a real expert, $O = \bigcup_{i\in R} B_{\beta(i)}$. The observation is a deterministic function of the group-label trace,
so additional observations add nothing (Theorem~\ref{thm:group}); the price is that group labels are
revealed, including on the shared history of related requests, where they are identical and their
first difference marks new content. Section~\ref{sec:decode} shows that this price is high: groups
small enough to save work still leak attributes.

Table~\ref{tab:props} summarizes the mechanisms: routing noise costs utility; fresh decoys fail under
repetition; prefix keying leaks shared history; whole-input-keyed decoys and static grouping are
repetition-robust but partial; only full coverage reaches chance under every observer. All decoy and
grouping mechanisms leave the output unchanged.

\begin{table}[t]
\centering
\caption{Mechanisms against repeated, shared-prefix, and repeated-decoding queries, and their
protection at full coverage; all leave the output exact. $^a$targeted noise reveals its targeting;
$^b$prefill only; $^c$at $g{=}E$; $^d$prefixes share group labels.}
\label{tab:props}
\small
\setlength{\tabcolsep}{1.4pt}\begin{tabular}{lccccc}
\toprule
Mechanism & Repeat & Prefix & Decode & Full cov. & Cost \\
\midrule
Routing noise & leaks$^a$ & -- & -- & -- & loss \\
Fresh random decoys & \ding{55} & \ding{51} & \ding{55} & chance & $\le m/k$ \\
Prefix-keyed decoys & \ding{51} & \ding{55} & \ding{55} & chance & $\le m/k$ \\
Whole-input decoys & \ding{51} & \ding{51} & n/a$^b$ & chance & $\le m/k$ \\
Static grouping & \ding{51} & \ding{55}$^d$ & \ding{51} & chance$^c$ & $\le$ full \\
All experts & \ding{51} & \ding{51} & \ding{51} & chance & see Tab.~\ref{tab:physcost} \\
\bottomrule
\end{tabular}

\end{table}

% ============================================================
\section{Implementation and Cost}
\label{sec:cost}
% ============================================================

We implement decoy execution in vLLM \cite{kwon2023vllm} for two open-weight MoE models,
OLMoE-1B-7B \cite{muennighoff2024olmoe} (64 experts, top-8, 16 layers) and Granite-3.0-1B-A400M
\cite{granite2024} (32 experts, top-8, 24 layers). vLLM's fused MoE kernels size their work from the
number of expert columns per token, so after the model's own router has chosen the top-$k$ experts we
append the $n_{\text{dummy}}$ decoys, drawn on the GPU, with mixing weight exactly 0. The kernel then
executes every decoy and adds $+0$ to the output; $n_{\text{dummy}} = E - k$ executes every expert.
Everything else, including CUDA graphs and kernel autotuning, is unchanged. To test production-like
expert counts we add Qwen3-30B-A3B \cite{qwen3} (128 experts, top-8, 48 layers, 30B parameters) and
Ling-mini-2.0 \cite{ling2025} (256 experts, top-8, group-limited, as in DeepSeek-V3).
Table~\ref{tab:physcost} reports the cost on an NVIDIA H200 for all three models and on an A100 for
OLMoE and Granite (Qwen3 on an H100 NVL is reported in the text): prefill throughput for 64 prompts of 512 tokens, and
per-step decoding latency with 128-token prompts at batch 1 to 128, each relative to the same
deployment without decoys (medians of three runs). Undefended throughput is 179k tokens/s (H200 OLMoE) and 71k tokens/s (H200 Qwen3), at 1.5--5.8 and 4.0--13.4\,ms per decoding step.

\begin{table*}[t]
\centering
\caption{vLLM cost of physically executed decoys, relative to the undefended deployment (prefill:
inverse throughput; decode: per-step latency; EP rows: expert parallelism over two GPUs). Bottom rows:
the share of a layer's experts touched by one decode step.}
\label{tab:physcost}
\small
\setlength{\tabcolsep}{6pt}\begin{tabular}{lllrrrrr}
\toprule
& & & Prefill & \multicolumn{4}{c}{Decode, batch} \\
\cmidrule(lr){5-8}
GPU & Model & $m/k$ & 64$\times$512 & 1 & 8 & 32 & 128 \\
\midrule
H200 & OLMoE & 2 & 1.71 & 1.62 & 1.49 & 1.25 & 1.13 \\
 & & 4 & 3.04 & 2.23 & 1.64 & 1.34 & 1.24 \\
 & & 8 (full) & 5.72 & 3.28 & 1.68 & 1.58 & 1.51 \\
 & Granite & 2 & 1.60 & 1.68 & 1.53 & 1.38 & 1.15 \\
 & & 4 (full) & 2.78 & 2.03 & 1.59 & 1.48 & 1.30 \\
A100 & OLMoE & 2 & 1.67 & 1.56 & 1.49 & 1.22 & 1.12 \\
 & & 8 (full) & 5.63 & 3.87 & 1.73 & 1.42 & 1.44 \\
 & Granite & 2 & 1.69 & 1.70 & 1.38 & 1.32 & 1.28 \\
 & & 4 (full) & 2.97 & 2.08 & 1.43 & 1.39 & 1.37 \\
H200 & Qwen3 & 2 & 1.60 & 1.57 & 1.83 & 1.92 & 1.65 \\
 & & 4 & 2.77 & 2.13 & 2.40 & 2.05 & 2.04 \\
 & & 8 & 5.10 & 3.04 & 2.71 & 2.19 & 3.02 \\
 & & 16 (full) & 9.75 & 4.80 & 2.86 & 2.60 & 4.96 \\
2$\times$H200 & Qwen3 & 4 & 2.35 & 1.60 & 1.97 & 1.72 & 1.50 \\
\quad EP & & 16 (full) & 7.94 & 3.10 & 2.34 & 2.36 & 2.14 \\
H200 & Ling & 4 & 2.53 & 1.76 & 2.12 & 2.31 & 1.77 \\
 & & 32 (full) & 16.0 & 5.84 & 3.30 & 3.52 & 2.80 \\
\midrule
\multicolumn{4}{l}{Experts touched (\%): OLMoE} & 13 & 53 & 86 & 95 \\
\multicolumn{4}{l}{\quad Granite / Qwen3} & 25 / 6 & 76 / 24 & 94 / 37 & 98 / 50 \\
\multicolumn{4}{l}{\quad Ling} & 3 & 16 & 33 & 49 \\
\bottomrule
\end{tabular}

\end{table*}

The cost depends on how much of the expert pool a batch's real routing already uses. For OLMoE and
Granite (64 and 32 experts), a 32-token decode batch touches 86\% and 94\% of each layer's experts, so
covering the rest adds few weight reads in memory-bound decoding: full coverage costs 1.30--1.73$\times$
per step at batch 8 to 128 on both GPUs, far below the nominal $m/k$ of 4 or 8. Qwen3 breaks this
argument. With 128 experts and concentrated routing, a decode batch touches only 24\%, 37\%, and 50\%
of each layer's experts at batch 8, 32, and 128, far below the 40\%, 87\%, and 100\% that uniform
routing would give, so full coverage costs 2.6--5.0$\times$ per decoding step at those batch sizes and
4.8$\times$ at batch 1 on the H200 (3.0--3.3$\times$ and 5.1$\times$ on an H100 NVL); at batch 128 the
H200, with its higher memory bandwidth, becomes compute-bound under the 16-fold expert work. Prefill
is compute-bound and scales with the expert FLOPs: full coverage costs 2.8--3.0$\times$ for Granite,
5.6--5.7$\times$ for OLMoE, and 9.8--10.3$\times$ for Qwen3, and 1.6--1.7$\times$ at $m/k{=}2$ for all
three. With 256 experts (Ling), a decode batch touches 16\%, 33\%, and 49\% of each layer's experts at batch
8, 32, and 128, and full coverage costs 2.8--3.5$\times$ per decoding step at those batch sizes and
5.8$\times$ at batch 1 on the H200 (3.3--4.1$\times$ and 6.8$\times$ on the H100), and 16$\times$ for
prefill, against a nominal $m/k$ of 32. Corollary~\ref{cor:cost} explains these numbers. Hiding single-expert changes up to
$\epsilon{=}0.1$ requires at least $\epsilon + (1-\epsilon)E/k$ times the expert work, which bounds
prefill from below up to the share of non-expert work; and in decoding every token of a batch must
cover a $(1-\epsilon)$ share of each layer's experts while real routing reads only the share in the
last rows of Table~\ref{tab:physcost}, so memory-bound decoding costs at least roughly $(1-\epsilon)$
divided by that share: $2.4\times$ for Qwen3 and $2.7\times$ for Ling at batch 32 (measured:
$2.6\times$ and $3.5\times$ on the H200) but only
$1.05\times$ for OLMoE. Static grouping is bounded by the
full-coverage rows. Decoys add exactly zero, so outputs can change only through floating-point accumulation order,
since the kernel's tile selection depends on the number of expert columns, as it does on the batch.
Greedy generations for four test prompts match the undefended deployment in every configuration but
two (H100, Ling, $m/k{=}4$ and 32: divergence after 5--30 tokens); prompt log-probabilities differ
by at most 0.21 there, 0.08 in one A100 OLMoE configuration, and $2{\times}10^{-4}$ elsewhere.

\textbf{Expert parallelism.} Large MoE models are served with experts sharded across GPUs. We serve Qwen3 with vLLM's expert
parallelism over two GPUs, injecting decoys in every worker by a plugin. Full coverage costs 7.9$\times$ for prefill and 2.1--3.1$\times$ per
decoding step on two H200s (Table~\ref{tab:physcost}) and 5.3$\times$ and 2.4--3.2$\times$ on two
H100 NVLs; $m/k{=}4$ costs 1.5--2.1$\times$ per step on both. The ratios are below the single-GPU ones
because communication, which vLLM's default all-gather dispatch performs regardless of the
experts chosen, takes a larger share of each step, but full
coverage remains a multiple of the undefended latency. Outputs are bitwise identical.

% ============================================================
\section{Evaluation}
\label{sec:eval}
% ============================================================

\textbf{Models and data.} We use (i) 4-layer character-level MoE models we train with 8 (top-2), 32
(top-4), and 64 (top-4) experts on public-domain prose (Appendix~\ref{app:details}), with four
attribute tasks on 128-character windows; (ii) OLMoE and Granite with the same tasks on 32-token
windows; and (iii) real prompts: from WildChat-1M \cite{zhao2024wildchat} (one 60k-conversation shard,
English prompts), \emph{user nationality} (United States vs.\ Russia, China, Morocco, Germany, India,
from the conversation metadata) and \emph{sensitive content} (maximum OpenAI moderation score over
sexual, violence, harassment, self-harm, and hate above 0.1 vs.\ below 0.01), with train and test
users disjoint; and \emph{medical} and \emph{code} requests, ChatDoctor-HealthCareMagic
\cite{li2023chatdoctor} and CodeAlpaca \cite{codealpaca2023} prompts against Dolly-15k
\cite{dolly2023}. Each sample is the first 32 tokens of the user's prompt.

\textbf{Attackers and protocol.} The \emph{mean-pool} attacker is an MLP on the window-mean
per-layer expert-usage frequency. The \emph{DeepSets} attacker applies an MLP to each position's
observed $L{\times}E$ trace, averages over positions, and classifies, so it also sees which experts
co-occur at a position. A stronger \emph{Transformer} attacker encodes the ordered per-token trace with
a self-attention encoder; it matches the others undefended (medical/code 98.7--99.7\%, sensitive
74.7--80.3\%, nationality 58.3--64.9\% on both models) and, like them, falls to exactly 50.0\% under
full coverage, so the drop to chance is not an artifact of a weak attacker. All attackers are adaptive. Every accuracy is a 5-seed mean; each seed draws
150 samples per class for training and 150 for testing from disjoint corpus halves (disjoint users for
WildChat) and re-initializes the attacker. Router noise on the open-weight models is calibrated to the
small model's utility cost: OLMoE $\sigma{=}0.5, 1.25$ (+4.1\%, +27.8\% loss), Granite
$\sigma{=}0.35, 0.8$ (+3.4\%, +32.6\%), in units of each layer's logit standard deviation.

\subsection{RQ1: How much does routing reveal?}

Without defense, a per-position decoder recovers 93.5\% of characters from the routing of our
8-expert model, and the named-entity attacker reaches 68.2\%, 71.7\%, and 74.9\% with 8, 32, and 64
experts. Open-weight models leak more: on the book tasks, clean accuracy is 64.5--98.9\% on OLMoE and
68.7--97.1\% on Granite. On real prompts (Table~\ref{tab:ow-attr}), routing reveals nationality
(69.2\% on OLMoE, 60.7\% on Granite), sensitive content (79.4\%, 76.4\%), and medical and coding
requests (99.0--99.5\%). The position-aware attacker can expose substantially more than the mean-pool
attacker (Granite named entity: 94.8\% vs.\ 79.8\%). The domain tasks compare different source
datasets, so their accuracy includes dataset style; the WildChat tasks do not have this confound.

\begin{table*}[t]
\centering
\caption{Attribute inference from the first 32 tokens of real prompts (DeepSets attacker, 5-seed
means, \%). Columns: undefended; router noise ($+28\%/+33\%$ loss); decoys ($m/k{=}2.5$); grouping
($g{=}E/4$); full coverage.}
\label{tab:ow-attr}
\small
\begin{tabular}{l rrrrr rrrrr}
\toprule
& \multicolumn{5}{c}{OLMoE-1B-7B ($E{=}64$, $k{=}8$)} & \multicolumn{5}{c}{Granite-3.0-1B-A400M ($E{=}32$, $k{=}8$)} \\
\cmidrule(lr){2-6}\cmidrule(lr){7-11}
Attribute (real prompts) & Clean & Noise & $m/k{=}2.5$ & $g{=}E/4$ & Full & Clean & Noise & $m/k{=}2.5$ & $g{=}E/4$ & Full \\
\midrule
User nationality (WildChat) & 69.2 & 65.2 & 65.4 & 60.6 & \textbf{50.0} & 60.7 & 58.3 & 57.0 & 56.9 & \textbf{50.0} \\
Sensitive content (WildChat) & 79.4 & 78.1 & 79.9 & 76.1 & \textbf{50.0} & 76.4 & 73.5 & 72.0 & 69.7 & \textbf{50.0} \\
Medical consultation & 99.0 & 99.0 & 98.9 & 87.8 & \textbf{50.0} & 99.2 & 98.7 & 98.0 & 91.4 & \textbf{50.0} \\
Code request & 99.5 & 99.4 & 99.3 & 89.4 & \textbf{50.0} & 99.2 & 99.5 & 98.7 & 98.5 & \textbf{50.0} \\
\bottomrule
\end{tabular}

\end{table*}

\subsection{RQ2: Does leakage survive weaker observers?}
\label{sec:weak}

Our attacks see each decision's executed expert set for one request, an upper bound on what a real
side channel delivers. We therefore re-run the real-prompt attacks offline on the recorded routing
under weaker observation models (Table~\ref{tab:weak}): a \emph{noisy} observer that misses each
executed expert with probability 0.5 and reports false positives at 2\%; an observer of \emph{one
layer} only (the middle MoE layer); a \emph{load} observer that sees each layer's expert load over the
request but not which expert carries it (counts sorted per layer), as a timing or load channel would;
and a \emph{batch} observer that sees per-layer expert load summed over a batch of $B$ requests, the
victim's and $B{-}1$ other users' from the same split.

\begin{table*}[t]
\centering
\caption{Attribute inference from real prompts under weaker observers (adaptive; the better of the
mean-pool and DeepSets attackers; \%, 5-seed means): undefended / uniform decoys at $m/k{=}2.5$. Full
coverage gives 50.0\% under every observer (50.2\% with false positives).}
\label{tab:weak}
\small
\setlength{\tabcolsep}{3.2pt}\begin{tabular}{l cccc cccc}
\toprule
& \multicolumn{4}{c}{OLMoE-1B-7B} & \multicolumn{4}{c}{Granite-3.0-1B-A400M} \\
\cmidrule(lr){2-5}\cmidrule(lr){6-9}
Observer & Nationality & Sensitive & Medical & Code & Nationality & Sensitive & Medical & Code \\
\midrule
Full trace & 69 / 66 & 80 / 80 & 99 / 99 & 100 / 99 & 61 / 58 & 76 / 73 & 99 / 98 & 99 / 99 \\
Noisy (50\% missed) & 67 / 65 & 80 / 79 & 99 / 99 & 99 / 99 & 57 / 53 & 77 / 69 & 99 / 95 & 99 / 99 \\
One layer & 63 / 60 & 73 / 75 & 98 / 95 & 100 / 99 & 57 / 54 & 70 / 58 & 95 / 87 & 99 / 93 \\
Load, no identities & 60 / 55 & 69 / 64 & 90 / 85 & 98 / 99 & 57 / 51 & 68 / 61 & 94 / 61 & 98 / 92 \\
Batch of 4 & 52 / 54 & 60 / 61 & 65 / 64 & 64 / 66 & 53 / 50 & 60 / 56 & 67 / 67 & 66 / 68 \\
Batch of 16 & 53 / 51 & 55 / 57 & 56 / 59 & 55 / 58 & 52 / 50 & 54 / 49 & 54 / 54 & 57 / 56 \\
Batch of 64 & 51 / 50 & 49 / 50 & 51 / 51 & 51 / 53 & 50 / 50 & 49 / 51 & 52 / 50 & 52 / 50 \\
\bottomrule
\end{tabular}

\end{table*}

Leakage is robust to the quality of the observation. Missing half of all activations changes little;
a single layer, or loads without expert identities, still reveals medical and coding requests with
90--100\% (OLMoE) and sensitive content with 69--73\%. What does dilute it is aggregation across
users: if the observer sees the batch's total load and cannot attribute it to a request, accuracy
falls to 52--67\% with 4 requests per batch, 52--57\% with 16, and 49--52\% with 64, below the
attribute-independent bound $(1+p_B)/2$ = 68.8\%, 59.8\%, and 55.0\% that Theorem~\ref{thm:batch}
gives for any attacker. Per-request
attribution is therefore the crux of the threat. An attacker who injects $c$ of the $B-1$
others and subtracts their load faces only the $B-1-c$ honest ones (Corollary~\ref{cor:inject}): with 3
left, medical and coding requests leak 63--67\%; with none, the 99\% single-request accuracy returns. Partial decoys help only where they cover much of the pool: on OLMoE, 12 decoys (21\% of the 56
non-real experts) change accuracy by at most 6 points under any observer; on Granite (half of 24 covered)
they help only weaker observers (medical 94\%$\to$61\% for the load observer), consistent with
Theorem~\ref{thm:coverage}. Full coverage reaches chance under every observer.

\textbf{Any expert-set channel.} A physical side channel is described by two numbers: the recall $r$
with which a truly executed expert is observed and the false-positive rate $f$ on the rest. We sweep
both on the recorded routing---the observation is that noisy function of the real executed set, with no
defense and under full coverage. Undefended, leakage is insensitive to fidelity: even at $r{=}0.25,\
f{=}0.1$, medical and coding requests still leak 88--100\% (OLMoE) and 89--99\% (Granite), sensitive
content 72--80\%, and nationality 58--68\%. Under full coverage every
token's real set is the whole pool, so the channel observes an $r$-random subset of all experts for
every input: the attacker is at chance (48--52\%) at every $(r,f)$, on both models and all four tasks.
This is the empirical companion to Theorem~\ref{thm:coverage}: full coverage gives total variation zero
for an observer of the executed set, so by data processing any noisy function of it---the cache,
page-fault, and timing channels of \cite{moecho2025,gatebleed2025} included---does no better. We
characterize what any such channel recovers rather than reproducing its extraction.

\subsection{Optimizing the partition}\label{sec:optpart}
Theorem~\ref{thm:partition} reduces repetition-robust trace privacy to the choice of expert partition,
raising the question whether some partition hides an attribute more cheaply than full coverage. Two
experiments answer no.

\emph{Choosing the partition.} For each group count $G$ we build four per-layer partitions---contiguous,
random, co-activation clustering, and one optimized to balance per-expert attribute discriminability
within each group---and measure the mean-pool attacker and the execution overhead. Below full-coverage
overhead the strongly routed attributes stay at their undefended level: medical and coding requests leak
96--100\% for every partition down to 24\% overhead, and an aggressive per-layer swap search that drives a
linear attacker to its training floor still leaves the test attacker at 99.7--100\%. Co-activation
clustering lowers overhead at equal leakage (51\% vs.\ 69\% at $G{=}8$) but no partition lowers leakage at
equal overhead; weaker attributes behave the same within noise.

\emph{Training the router.} A fixed model already routes the attribute to distinct groups, so we next
train the router to be group-invariant: a two-genre MoE trained from scratch with a gradient-reversal
adversary on its per-group routing. The genre attacker falls from 85\% only as held-out loss rises---to
82\% at no cost, but to 62\% only at a 42\% loss increase---and never reaches chance. Training-time
routing trades utility for privacy at the same poor rate as perturbing a fixed model
(Section~\ref{sec:lower}), and does not escape the coverage cost.

\emph{Aligning the batch load.} A cheaper-to-observe target is the per-expert load summed over a batch;
against a batch the attacker controls (all one class, where dilution---Theorem~\ref{thm:batch}---does not
help), capacity padding flattens the load to a content-independent vector. Its cost is the load's
$\max/\mathrm{mean}$ ratio, which stays at $1.6$--$5\times$ and does not fall with batch size, because MoE
routing is systematically skewed (OLMoE $\max/\mathrm{mean}\approx4.9$ even at a batch of 64): cheaper than
full coverage but still a multiple, and not amortized away.

All three close the design space Theorem~\ref{thm:partition} opened: for an attribute whose routing
signature is distributed, no partition, routing objective, or batch alignment hides it below the cost of
Theorem~\ref{thm:coverage}. Full coverage is not one option among many but effectively the only partition
that reaches chance.

\subsection{RQ3: Protection versus overhead}
\label{sec:naive}
\label{sec:ek}

Full coverage reaches exactly 50.0\% in every seed of every task on every model
(Appendix~\ref{app:perturb} and Table~\ref{tab:ow-attr}), independent of the attribute's margin: every expert
appears at every position, so the observation is constant. Noise does not come close: on real
prompts, noise costing about 30\% of the loss removes at most 4 points, and on the open-weight book
tasks 0.2--9.1 points, with no ordering by margin (OLMoE genre loses 0.2, named entity 9.1).

Table~\ref{tab:ow-book} shows the same contrast for the book tasks on the open-weight models.

\begin{table*}[t]
\centering
\caption{Book-text attributes on open-weight models (mean-pool attacker, 5-seed means, \%):
undefended; router noise (headers give the loss increase); decoys at partial and full coverage.}
\label{tab:ow-book}
\small
\begin{tabular}{l rrrrr rrrrr}
\toprule
& \multicolumn{5}{c}{OLMoE-1B-7B} & \multicolumn{5}{c}{Granite-3.0-1B-A400M} \\
\cmidrule(lr){2-6}\cmidrule(lr){7-11}
Attribute (book text) & Clean & +4\% & +28\% & $m/k{=}2.5$ & Full & Clean & +3\% & +33\% & $m/k{=}2.5$ & Full \\
\midrule
Dialogue vs.\ narration & 88.1 & 84.5 & 83.9 & 86.1 & \textbf{50.0} & 90.7 & 89.5 & 89.2 & 81.3 & \textbf{50.0} \\
Genre & 98.9 & 99.3 & 98.7 & 99.1 & \textbf{50.0} & 97.1 & 96.7 & 91.4 & 96.6 & \textbf{50.0} \\
Named-entity mention & 82.4 & 76.1 & 73.3 & 67.9 & \textbf{50.0} & 85.8 & 83.1 & 81.5 & 65.8 & \textbf{50.0} \\
Topic keyword & 64.5 & 65.7 & 63.7 & 64.2 & \textbf{50.0} & 68.7 & 68.9 & 63.1 & 66.7 & \textbf{50.0} \\
\bottomrule
\end{tabular}

\end{table*}

\begin{figure}[t]
\centering
\includegraphics[width=\columnwidth]{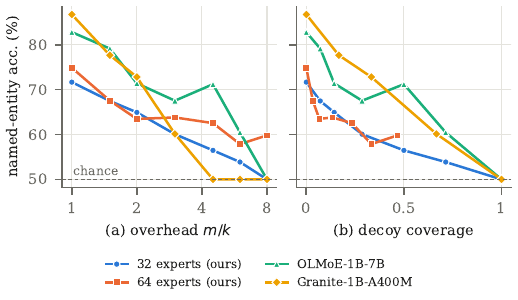}
\caption{Named-entity attacker accuracy (mean-pool, 5-seed means, \%) versus (a) decoy overhead and
(b) the share of the non-real expert pool covered. Only full coverage reaches chance.}
\label{fig:coverage}
\end{figure}

Partial coverage helps only in proportion to the share of the pool it covers
(Table~\ref{tab:overhead}, Figure~\ref{fig:coverage}). On the 32-expert model, 1.5--3$\times$ removes 19--53\% of the attacker's
margin. At $8\times$ the 64-expert model's decoys cover under half of its 60 non-real experts and the
attacker keeps 59.8\% ($\pm$5.3); at matched \emph{coverage} rather than overhead the models agree
(64 experts at 47\%: 59.8\%; 32 experts at 29\% and 50\%: 60.1\% and 56.5\%), and so do OLMoE and
Granite (71\% coverage: 60.5\%; 67\%: 60.1\%), so the required overhead grows with $E/k$. Feature
dimensionality differs between models, so we treat this as suggestive. On real prompts, decoys at
$2.5\times$ barely help (Table~\ref{tab:ow-attr}).

Naive attackers overstate protection throughout: at $n_{\text{dummy}}{=}3$ the naive named-entity
attacker is at 50.7\% and the adaptive one at 55.7\%; on OLMoE at high noise, 52.9\% vs.\ 73.3\%.

\begin{table}[t]
\centering
\caption{Adaptive named-entity accuracy (\%) versus decoy overhead, 32- and 64-expert models (5-seed
means unless noted).}
\label{tab:overhead}
\small
\setlength{\tabcolsep}{2.2pt}\begin{tabular}{lrrrrrrr}
\toprule
$m/k$ & 1 & 1.5 & 2 & 3 & 4.5 & 6 & 8 \\
\midrule
32e, seed 0 & 76.7 & 71.7 & 68.3 & 64.7 & 58.3 & 55.0 & 50.0 \\
32e, mean & 71.7 & 67.5 & 64.9 & 60.1 & 56.5 & 53.9 & 50.0 \\
64e, mean & 74.9 & 67.5 & 63.5 & 63.8 & 62.5 & 57.9 & 59.8 \\
\bottomrule
\end{tabular}

\end{table}

\subsection{RQ4: Do the mechanisms resist repeated and cross-turn observation?}
\label{sec:rq6}
\label{sec:openweight}

Table~\ref{tab:openweight} repeats the mechanism-level experiments on the open-weight models. The
loss is bitwise unchanged even with all 56 non-real experts of OLMoE executed, as it is on all three
small models; fresh random decoys are broken by six repeats; both deterministic keyings sit exactly at
the 40\% floor; prefix keying reproduces shared-prefix traces while whole-input keying leaves no
agreeing position. Across $T$ greedy requests, fresh-nonce decoys collapse to complete compromise
(Tables~\ref{tab:turns} and~\ref{tab:openweight}), at the rate Proposition~\ref{prop:decode} predicts
(8 experts: 40.0, 57.1, 84.2, 98.8, 100\%; OLMoE: 40.0, 75.7, 98.5, 100\%), while static grouping
stays exactly at its floor with zero variation across repeats. Repetition invariance needs only that a request's real routing be deterministic under a fixed
deployment (model, kernels, batching), not bitwise determinism across configurations. This holds in
vLLM on an NVIDIA GPU: across all decoy counts, greedy generations and log-probabilities match the
undefended run for every H200 model (Section~\ref{sec:cost}); the only exceptions are
cross-configuration (H100 tiling), not cross-request. We ran the mechanism experiments on CPU.

\begin{table}[t]
\centering
\caption{Intersection-attack precision (\%) after $T$ observations of unchanged content (8 experts,
$g{=}4$).}
\label{tab:turns}
\small
\setlength{\tabcolsep}{4pt}\begin{tabular}{lrrrrr}
\toprule
Turns $T$ & 1 & 2 & 4 & 8 & 16 \\
\midrule
Fresh-nonce decoys & 40.0 & 59.3 & 87.3 & 99.0 & \textbf{100.0} \\
Static grouping & 25.0 & 25.0 & 25.0 & 25.0 & \textbf{25.0} \\
\bottomrule
\end{tabular}

\end{table}

\begin{table}[t]
\centering
\caption{Mechanism-level results on open-weight models (\%). $\Delta L$: four 256-token windows;
repeated query: 5 inputs $\times$ 128 tokens, 6 passes; prefix: 5 pairs edited at token 40;
cross-turn: 16 greedy requests $\times$ 12 steps.}
\label{tab:openweight}
\small
\setlength{\tabcolsep}{3pt}\begin{tabular}{lrr}
\toprule
Measurement & OLMoE & Granite \\
\midrule
$|\Delta L|$, $n_d{=}k$ / $E{-}k$ & 0 / 0 & 0 / 0 \\
Repeated-query prec., fresh & 99.9 & 95.6 \\
\quad prefix / whole-hash & 40 / 40 & 40 / 40 \\
Prefix agreement, prefix / whole & 100 / 0 & 100 / 0 \\
Fresh nonce, $T{=}1,2,4$ & 40, 76.5, 98.8 & 40, 57.5, 84.7 \\
\quad $T{=}8, 16$ & 100, 100 & 98.8, 100 \\
Static grouping, $g{=}4$, all $T$ & 29.0 & 35.0 \\
\bottomrule
\end{tabular}

\end{table}

Grouping's single-shot protection depends on $g/E$. With the mean-pool attacker it matches decoys at
comparable revealed-set size on the 8-expert model (58.1\% vs.\ 55.7\%, within the seed std.\ of
2.8--6.0 points), and on the 32-expert model $g \in \{4,8,16\}$ gives 68.9\%, 65.3\%, and 51.9\%.
Against the DeepSets attacker it is weaker than uniform decoys at matched overhead, and at $g{=}E/4$
it leaves 57--99\% on real prompts (Table~\ref{tab:ow-attr}). At $g{=}E/2$, where $k{=}8$ real
experts almost always touch both halves, the open-weight book tasks are at 49.9--56.5\% (OLMoE) and
50.1--53.7\% (Granite). Grouping's role is the decode phase, where its immunity to accumulation is
what matters.

\subsection{RQ5: Does decoding leak, and what protects it?}
\label{sec:decode}

All attacks so far observe the prompt. To test the decode phase, each real prompt is continued by 32
greedily generated tokens, and the attacker sees only the routing of the generated tokens
(Table~\ref{tab:decode}). Generation leaks the prompt's attributes almost as much as the prompt
itself: medical and coding requests are recognized with 98--99\% and sensitive content with 78--80\%
from the continuation alone. Single-shot decoys at $m/k{=}2.5$ do not help. Static grouping protects
only at $g{=}E/2$, where $k{=}8$ real experts touch both halves at every decision, so every expert is
executed and the mechanism coincides with full coverage. At $g{=}E/4$ it already executes 92--93\% of
the experts on average ($m/k$ = 7.35 for OLMoE, 3.72 for Granite), yet still reveals sensitive content,
medical, and coding requests with 71--98\%: which groups are touched reveals the attribute. Consistent with
Theorem~\ref{thm:coverage}, the decode phase too needs essentially full execution; static grouping's
remaining value is that it keeps the cumulative trace from improving under repetition.

\begin{table}[t]
\centering
\caption{Attribute inference from the routing of 32 generated tokens only (better of mean-pool and
DeepSets, adaptive, \%, 5 seeds): OLMoE / Granite. $g{=}E/4$ executes 92--93\% of the experts and
$g{=}E/2$ all of them.}
\label{tab:decode}
\small
\setlength{\tabcolsep}{2.4pt}\begin{tabular}{lcccc}
\toprule
Defense (decode) & Nationality & Sensitive & Medical & Code \\
\midrule
None & 65 / 58 & 80 / 78 & 99 / 99 & 99 / 98 \\
Decoys, $m/k{=}2.5$ & 65 / 52 & 81 / 77 & 99 / 97 & 99 / 98 \\
Grouping, $g{=}E/4$ & 55 / 54 & 77 / 71 & 98 / 95 & 98 / 98 \\
Grouping, $g{=}E/2$ & 51 / 53 & 53 / 51 & 53 / 59 & 62 / 57 \\
Full coverage & 50 / 50 & 50 / 50 & 50 / 50 & 50 / 50 \\
\bottomrule
\end{tabular}

\end{table}

\subsection{RQ6: Can partial coverage be done better?}

Uniform decoys shift every expert's expected count by the same amount, so a window-averaged attacker
still sees the real usage profile. We test three alternatives at equal overhead, all deterministic in
(key, input): \emph{mimic} decoys drawn in proportion to population expert usage; \emph{balanced}
decoys that water-fill each layer's window toward uniform usage (possible in prefill, where a layer
routes all positions before its experts run); and static grouping with a partition that clusters
\emph{co-activated} experts.

\begin{table}[t]
\centering
\caption{Adaptive accuracy (\%, 5 seeds) for partial-coverage designs at equal overhead. Balanced
decoys defeat the mean-pool attacker but are worse than uniform against a position-aware one.}
\label{tab:partial}
\small
\setlength{\tabcolsep}{2.5pt}\begin{tabular}{lrrrr}
\toprule
OLMoE, $m/k{\approx}4.5$ & \multicolumn{2}{c}{Named entity} & \multicolumn{2}{c}{Dialogue} \\
\cmidrule(lr){2-3}\cmidrule(lr){4-5}
Scheme & Mean & DeepSets & Mean & DeepSets \\
\midrule
None (clean) & 82.3 & 85.0 & 87.9 & 87.3 \\
Uniform decoys & 72.2 & \textbf{69.8} & 79.7 & \textbf{79.5} \\
Mimic decoys & 72.6 & 71.8 & 75.3 & 75.6 \\
Balanced decoys & \textbf{50.0} & 79.7 & \textbf{53.4} & 89.4 \\
\bottomrule
\end{tabular}

\end{table}

None beats uniform decoys against the stronger attacker (Table~\ref{tab:partial}; all tasks,
overheads, and both models in the released logs). Mimic decoys stay within a few points of uniform.
Balanced decoys drive the mean-pool attacker to chance, yet the DeepSets attacker does better than
against uniform decoys (79.7\% vs.\ 69.8\%), and on dialogue better than against no defense (89.4\%
vs.\ 87.3\%), because placing decoys where real usage is low makes the decoys a function of the real
routing. Co-activation grouping lowers overhead at a given $g$ (OLMoE $g{=}8$: $3.7\times$ instead of
$5.5\times$) but leaks more at matched overhead (named entity, $\approx 3.5\times$: 86.5\% vs.\ 84.7\%
for the index partition and 73.0\% for uniform decoys at $3\times$). This matches
Theorem~\ref{thm:coverage} and Proposition~\ref{prop:minimax}: in the worst case no mechanism beats
uniform decoys at equal cost, so any gain must exploit the routing distribution, and a stronger
attacker can exploit it back. Defenses should therefore be
evaluated against position-aware attackers, and partial coverage should not be tuned to one.

% ============================================================
\section{Discussion}
\label{sec:discussion}
% ============================================================

\textbf{Paying for coverage.} Full coverage is constant-time expert execution. It is the only
configuration that reaches chance on every task, and its security does not depend on keying,
repetition, or the attacker's features. With 32--64 experts it is modest where most serving time is
spent, because batched routing already touches most experts; with 128--256 experts it is not, and
Theorem~\ref{thm:coverage} shows the gap is inherent under expert-level observation. Cheaper
protection must come from the observer's side: serving every request in large, mixed batches dilutes
an aggregate observer (Theorem~\ref{thm:batch}), but not one who can isolate or control a batch, and
noisy, partial, or identity-free observation does not help the defender (Section~\ref{sec:weak}).

\textbf{Comparison with alternatives.} Table~\ref{tab:baselines} places full coverage against the other
mechanisms on three axes: what observable it hides, at what cost, and whether the model's output is
preserved exactly. Full coverage is the only one that hides the per-token executed set against any
observer while leaving the output bit-exact, at a cost that is modest at small expert counts and a
multiple of the base cost at large ones. The cheaper mechanisms each concede something: partial decoys
and capacity padding defend only weaker observers (a bounded-advantage or a load-only adversary);
cryptographic inference \cite{cryptomoe2025} hides routing even from the operator but at orders of
magnitude; trusted execution protects against the operator, not the cache/timing co-tenant that
motivates this work; isolating sensitive tokens on disjoint experts \cite{pwcmoe2025} still leaks the
group a token used; and perturbing routing (DP/noise) is the only one that changes the output. Full
coverage is orthogonal to the cryptographic and TEE lines and composes with them.

\begin{table*}[t]
\centering
\caption{Mechanisms for MoE routing privacy. Costs for full coverage and capacity padding are measured
(Table~\ref{tab:physcost}, Section~\ref{sec:optpart}); others are from their sources.}
\label{tab:baselines}
\small
\setlength{\tabcolsep}{6pt}
\begin{tabular}{llll}
\toprule
Mechanism & Hides from & Cost & Exact? \\
\midrule
Full coverage (ours)      & any expert-set obs.   & $1.3$--$5.8\times$ dec, $\le16\times$ pre & yes \\
Partial decoys ($m/k$)    & weak (bounded adv.)   & $\le m/k$                 & yes \\
Capacity padding          & load observer only    & $1.6$--$5\times$          & yes \\
PWC-MoE \cite{pwcmoe2025} & partial (leaks group) & modest                   & yes \\
TEE                       & operator, not co-tenant & low                    & yes \\
CryptoMoE \cite{cryptomoe2025} & routing incl.\ operator & $10^2$--$10^4\times$ & yes \\
Routing noise / DP        & needs random routing  & utility loss             & \textbf{no} \\
\bottomrule
\end{tabular}

\end{table*}

\textbf{Deployment guidance.} For models with few experts, execute all experts in both phases. For
models with many experts, budget for the measured cost or accept partial protection: in prefill,
use whole-input-keyed uniform decoys and treat the result as partial. For decoding,
execute all experts: static grouping does not degrade under repetition, but groups small enough to
save work still leak attributes of the generated text (Section~\ref{sec:decode}). Use
deterministic kernels, evaluate against adaptive, position-aware attackers, and do not tune decoy
placement against one attacker's features.

\textbf{What remains visible.} The mechanisms hide which experts execute, not how many tokens a
request has, attention cost, or cache state shared across requests; these are separate channels
\cite{carlini2024remote,auditcache2025,earlybird2024}.

% ============================================================
\section{Related Work}
% ============================================================

\textbf{Routing as an attack surface.} Hayes et al.\ show that expert-choice routing lets tokens in
one batch perturb each other \cite{hayes2024buffer}, and Yona et al.\ reconstruct a victim's prompt
with white-box access and batch control \cite{yona2024stealing}; both target expert-choice rather
than the token-choice top-$k$ routing of deployed models
\cite{jiang2024mixtral,deepseekv3_2024,fedus2022switch,lepikhin2021gshard}. MoEcho recovers prompts
from cache, page-fault, and GPU-counter side channels against top-$k$ routing \cite{moecho2025};
GateBleed extracts routing from accelerator timing \cite{gatebleed2025}. Carlini and Nasr show
black-box timing channels against production APIs \cite{carlini2024remote}, and Nuriyev and Kulp
measure how much text a routing trace reveals \cite{nuriyev2026expert}. We measure attribute leakage
on real prompts and defend against all of these observers.

\textbf{Defenses.} CryptoMoE hides routing by secure computation at private-inference cost
\cite{cryptomoe2025}; PWC-MoE isolates sensitive tokens on disjoint experts \cite{pwcmoe2025}. DP
training \cite{abadi2016deep,dpmoetraining2024} protects training data, not queries, and local DP
for gating \cite{tighterrisk2024} targets generalization rather than an adversary. Our mechanism
is closest to cover traffic \cite{chaum1981untraceable} and constant-time execution
\cite{kocher1996timing,percival2005cache,ristenpart2009hey}: full coverage is constant-time expert
execution. What is specific to MoE is the price. The secret-independent path costs $E/k$, a design
parameter that scaling has pushed from 4 (Mixtral) to 32 (DeepSeek-V3), and Theorem~\ref{thm:coverage}
shows that settling for advantage $\epsilon$ saves only an $\epsilon$ share of it. Oblivious RAM
hides which blocks are accessed at $O(\log N)$ overhead \cite{goldreich1996oram,stefanov2013path},
which is optimal \cite{larsen2018yes}; it escapes our bound only by moving the choice of expert into
memory and computation the observer cannot see, i.e., by changing the observation model. Applied to
expert weights, it would need a trusted GPU environment holding its stash and position map, and Path
ORAM would still read $4\log_2 E$ expert-sized blocks per routed expert, no fewer than $E/k$ for any
model we consider. We build on DP composition
\cite{dwork2006calibrating,dwork2016concentrated,bun2016concentrated,mironov2017renyi,mcsherry2007mechanism,dwork2010continual},
randomized response \cite{warner1965randomized,erlingsson2014rappor}, and serving systems
\cite{kwon2023vllm,yu2022orca}.

% ============================================================
\section{Limitations}
\label{sec:limits}
% ============================================================

\textbf{Scale and data.} Our own models are small proxies; the open-weight results show the effects
are not artifacts of that choice. Real-prompt results use one WildChat shard, English prompts, and
moderation scores as labels; other languages, user populations, and attributes are untested. The
attribute attackers are learned classifiers on the recorded trace; we evaluate weaker observers, and
expert-set channels across the $(r,f)$ fidelity grid, by degrading this trace offline
(Section~\ref{sec:weak}) rather than building the hardware probe.

\textbf{Cost and deployment.} Cost is measured in vLLM with fused MoE kernels, for models with up
to 256 experts (the largest, Ling-mini, has 16B parameters), on single GPUs and with expert
parallelism over two GPUs on one node. Multi-node expert parallelism, where all-to-all traffic
crosses the network and also scales with $m$, remains to be measured. We have not evaluated
composition with state that serving systems persist across turns, such as expert-signature caches
\cite{eldr2026} or KV-cache reuse, itself a timing channel \cite{auditcache2025,earlybird2024}.
Repetition invariance requires inference whose real routing is deterministic under a fixed deployment
configuration (Section~\ref{sec:rq6}).

\textbf{Analysis.} The upper bound is informative only near full coverage, and partial coverage
offers weak protection against position-aware attackers. The coverage lower bound assumes an
observer of each decision's executed set and need not hold for coarser observers; the batch bound
(Theorem~\ref{thm:batch}) assumes background requests independent of the victim's; injected requests
are covered by Corollary~\ref{cor:inject}, but correlated background traffic is not. The $E/k$ comparison is confounded by
feature dimensionality. Per-seed standard deviations of 2--6 points mean small differences should not
be over-read.

% ============================================================
\section{Conclusion}
% ============================================================

Which experts an MoE model executes reveals sensitive attributes of real prompts, and perturbing the
routing decision cannot hide this without degrading the model. Hiding it has a price, and we show
what the price is. Executing decoy experts leaves the output unchanged, and Theorem~\ref{thm:coverage}
shows that against an observer of the executed experts, any mechanism with advantage $\epsilon$ must
execute at least $\epsilon+(1-\epsilon)E/k$ times the experts of the undefended model; uniform decoys
meet the bound, and only full coverage reduces every attacker we test to chance. In vLLM this costs
1.3--1.7$\times$ per decoding step with 32--64 experts but 2.6--5.8$\times$ with 128--256, and
up to 16$\times$ for prefill. Cheap protection exists only for weaker observers: against one who
sees load aggregated over mixed batches, Theorem~\ref{thm:batch} bounds every attacker without
any extra execution. When full coverage is not affordable, prefill decoys must be keyed by the whole
input, and partial coverage, including static grouping in decoding, should be treated as weak.
Under two-GPU expert parallelism, full coverage still costs 2.1--3.2$\times$ per decoding step for a
128-expert model. Composition with production caching and multi-node deployments remain open.

\section*{Ethical Considerations}

This work measures an existing leakage channel in order to close it, and we designed it to avoid
creating new risk. The attribute experiments analyze routing we record from our own model instances on
prompts we submit ourselves; no third party, deployed service, or real user is probed or targeted. Data
is public (ChatDoctor, CodeAlpaca, Dolly) or one WildChat shard used under its license; we never print,
store, or redistribute prompt text, and use only coarse, dataset-provided labels. The side channels we
refer to are already publicly disclosed~\cite{moecho2025,gatebleed2025}; we introduce no new extraction
technique and release no exploit. We characterize what such a channel recovers by analyzing recorded
routing degraded to a given fidelity (Section~\ref{sec:weak}) rather than by building a hardware probe,
and our artifact contains the defense, the measurement harness, and the trace-analysis pipeline but no
microarchitectural extraction code, so it cannot be repurposed to attack third-party deployments. The
paper's purpose is defensive: it quantifies when routing leaks and provides a mechanism that provably
removes it, with its cost measured so operators can choose informedly. Should any follow-up surface a
previously undisclosed channel, we will follow coordinated disclosure with the affected vendors and the
original authors.

\section*{Acknowledgments}
Removed for double-blind review.

\bibliographystyle{IEEEtran}
\bibliography{references}

\appendices

\section{Indistinguishability Analysis}
\label{app:proof}

\textbf{Construction and assumptions.} For input $x$, decision $(l,t)$ has decoys
$D_{l,t}(x) = \textsc{Samp}(F_\kappa(h(x) \Vert t \Vert l), [E]\setminus R_{l,t}(x), n_{\text{dummy}})$
and observable $O_{l,t} = R_{l,t} \cup D_{l,t}$, $|O_{l,t}| = m$; the prefix-keyed variant uses
$h(x_{1..t})$. (A1) $F$ is a PRF (our prototype's $\mathrm{SHA\text{-}256}(\kappa\Vert\cdot)$ is one
only in the random-oracle model; HMAC-SHA-256 should be used). (A2) $h$ is collision resistant.
(A3) \textsc{Samp} maps a uniform seed to a uniform subset (the prototype's Mersenne-Twister shuffle
does not exactly; a cryptographic sampler should be used). (A4) $R_{l,t}(x)$ is deterministic in $x$.
$\mathcal{M}^*$ denotes the construction with $F_\kappa$ replaced by a random function.

\begin{definition}
Equal-length inputs $x^0,x^1$ are \emph{$(S,r)$-adjacent} if $R_{l,t}(x^0) = R_{l,t}(x^1)$ for
$(l,t)\notin S$ and $|R_{l,t}(x^0)\setminus R_{l,t}(x^1)| \le r$ on $S$; \emph{group-adjacent} under
partition $\beta$ if $\beta(R_{l,t}(x^0)) = \beta(R_{l,t}(x^1))$ everywhere. In game
$\mathrm{IND}_b$, $\mathcal{A}$ adaptively submits \emph{consistent} pairs ($x_i^0{=}x_j^0
\Leftrightarrow x_i^1{=}x_j^1$) and receives $\mathcal{M}(x_i^b)$; $\mathrm{Adv}$ is the difference in
output probabilities.
\end{definition}

Adjacency is defined on the routing two inputs induce rather than on their text: an attribute or a
token difference matters to a routing observer only through the decisions it changes, and $S$ and $r$
measure how many decisions change and by how much. Inputs of different length are distinguishable by
length alone and fall outside the definition. Consistency captures resending the same secret
content, which by Theorem~\ref{thm:rep} reveals nothing new.

\begin{theorem}[Repetition invariance]\label{thm:rep}
Under (A4), $\mathcal{M}$ is deterministic in $(\kappa,x)$, so repeated queries can be simulated and
add no advantage.
\end{theorem}

\begin{lemma}\label{lem:ideal}
$|\mathrm{Adv}_{\mathcal{M}} - \mathrm{Adv}_{\mathcal{M}^*}| \le 2\mathrm{Adv}^{\mathrm{prf}}_F +
2\mathrm{Adv}^{\mathrm{cr}}_h$, and in $\mathcal{M}^*$ without hash collisions all decoy sets of all
decisions of distinct queries are independent and uniform.
\end{lemma}
\begin{IEEEproof}
A PRF distinguisher simulates either game. The oracle inputs $h(x)\Vert t\Vert l$ are distinct across
decisions and across distinct inputs unless $h$ collides, so seeds are independent and uniform, and
(A3) makes subsets uniform.
\end{IEEEproof}

The prefix-keyed variant fails here: for inputs sharing $x_{1..t}$ the oracle inputs coincide at all
shared positions, which is the 100\% shared-prefix agreement we measure.

\begin{lemma}\label{lem:one}
If $|R\setminus R'| = r$ and $O$ is uniform over size-$m$ sets containing $R$ (resp.\ $R'$), then
$\mathrm{TV}(P_R,P_{R'}) = \delta(E,k,m,r) := 1 - \binom{E-k-r}{m-k-r}/\binom{E-k}{m-k}$, attained by
testing $R' \subseteq O$.
\end{lemma}
\begin{IEEEproof}
Both are uniform over $\binom{E-k}{m-k}$ sets; the common support is the sets containing $R\cup R'$, of
which there are $\binom{E-k-r}{m-k-r}$, and $\mathrm{TV} = 1 - |A\cap B|/N$ for uniform distributions
on equal-size sets.
\end{IEEEproof}

\begin{theorem}[Adaptive indistinguishability, prefill]\label{thm:ind}
If the distinct query pairs are $(S_i,r)$-adjacent, $i=1..q$, then $\mathrm{Adv}_{\mathcal{M}} \le
\sum_i (1-(1-\delta)^{|S_i|}) + 2\mathrm{Adv}^{\mathrm{prf}}_F + 2\mathrm{Adv}^{\mathrm{cr}}_h$ with
$\delta = \delta(E,k,m,r)$; at full coverage ($m{=}E$), $\delta = 0$.
\end{theorem}
\begin{IEEEproof}
Drop repeats (Theorem~\ref{thm:rep}) and pass to $\mathcal{M}^*$ (Lemma~\ref{lem:ideal}). Couple the two
games query by query with fixed adversary coins: while transcripts agree, both receive the same query;
decisions outside $S_i$ share a decoy draw, and decisions in $S_i$ use a maximal coupling that
disagrees with probability at most $\delta$ (Lemma~\ref{lem:one}), independently. A union bound over
queries bounds the probability that transcripts ever differ.
\end{IEEEproof}

The guarantee is total-variation, not $\varepsilon$-DP (an $O \not\supseteq R'$ has probability zero
under $R'$), and is informative only near full coverage: $\delta(8,2,5,1) = 0.5$ and
$\delta(64,8,20,1) = 0.79$, matching exact enumeration and the deployed sampler. Its value at every
coverage level is that repetition and shared prefixes cannot amplify the advantage.

\begin{proposition}\label{prop:decode}
For decode decoys $D_s = G(\kappa, x, y_{<s}, \nu)$: (i) if $G$ ignores the nonce $\nu$, two attempts
from one prompt share decoys until their content diverges; (ii) with a fresh $\nu$ per request, $T$
greedy requests give the intersection test advantage $1-(1-\delta)^T \to 1$ and expected precision
$k/(k+(E-k)p^T)$, $p = n_{\text{dummy}}/(E-k)$.
\end{proposition}
\begin{IEEEproof}
(i) $G$'s inputs coincide until divergence. (ii) Draws are independent; $R'\setminus R$ survives all
$T$ with probability $(1-\delta)^T$, and each of the $E-k$ non-real experts survives with probability
$p^T$.
\end{IEEEproof}

\begin{proposition}[Uniform decoys are minimax-optimal]\label{prop:minimax}
Let $\mathcal{M}$ map each $k$-set $R$ to any distribution over $m$-sets $O \supseteq R$. Then
$\max_{|R\setminus R'|=r} \mathrm{TV}(\mathcal{M}(R),\mathcal{M}(R')) \ge \delta(E,k,m,r)$, the value
attained by uniform decoys (Lemma~\ref{lem:one}).
\end{proposition}
\begin{IEEEproof}
For a permutation $\pi$ of the experts, $\mathcal{M}_\pi(O\,|\,R) := \mathcal{M}(\pi O\,|\,\pi R)$
has the same worst case, since $\pi$ preserves $|R\setminus R'|$. Let $\bar{\mathcal{M}}$ average
$\mathcal{M}_\pi$ over all $\pi$; by convexity of TV its worst case is no larger. $\bar{\mathcal{M}}$
is permutation-equivariant, and the pairs $(R,O)$ with $R\subseteq O$ form a single orbit, so
$\bar{\mathcal{M}}(\cdot\,|\,R)$ is uniform over the supersets of $R$, i.e.\ uniform decoys.
\end{IEEEproof}

Repeated observation collapses every trace mechanism onto a deterministic partition, which is the
organizing principle behind the constructions above.

\begin{theorem}[Reduction to a partition]\label{thm:partition}
Consider a per-decision mechanism that, on real set $R$, emits an observation $O$ with law $\mu_R$
(marginalizing its key and per-query randomness). Define $R\sim R'$ iff $\mu_R=\mu_{R'}$; let $\pi$ map
each $R$ to its class and $\Pi$ be the induced partition of routings. For any prior over inputs and any
adversary that observes $T$ independent replays of a fixed input, as $T\to\infty$ the Bayes-optimal
posterior over the routing trace converges almost surely to the posterior given the class trace
$(\pi(R_{l,t}))_{l,t}$. Hence the asymptotic advantage for distinguishing two inputs, or for guessing
any attribute, equals that of an adversary who observes the deterministic map $R_{l,t}\mapsto\pi(R_{l,t})$;
the mechanism's randomness contributes nothing in the limit.
\end{theorem}
\begin{IEEEproof}
Per decision, the empirical law of $O$ over $T$ replays converges a.s.\ to $\mu_R$ (Glivenko--Cantelli).
The map $R\mapsto\mu_R$ is constant on each class of $\Pi$ and injective across classes, so in the limit
the adversary learns $\pi(R)$ and no more. For $R\sim R'$ the likelihood of every observation sequence is
identical, so their posterior ratio stays at its prior value for all $T$ (indistinguishable); for
$R\not\sim R'$, $\mu_R\neq\mu_{R'}$, so by the law of large numbers the sequences are a.s.\ eventually
separated ($\mathrm{TV}\to1$), giving perfect distinction. Decisions are independent given the trace, so
the statement holds coordinatewise and composes over the request.
\end{IEEEproof}

Two consequences delimit the design space. A mechanism is \emph{non-degenerate} if distinct real sets
give distinct observation laws; then $\Pi$ is the identity, repeated observation recovers the full
routing, and there is no asymptotic protection. Fresh-nonce decoys are non-degenerate---a real expert
appears in every $O$, a decoy only sometimes---so the intersection attack of
Proposition~\ref{prop:decode} is this corollary, and its precision $k/(k+(E-k)p^T)\to1$ is the finite-$T$
rate of the collapse. Conversely, a mechanism protects in the limit iff it makes some $R\neq R'$
observationally equal, i.e.\ $\Pi$ is strictly coarser than the identity, and its asymptotic leakage is
exactly that of $\Pi$. A static expert partition $\beta$ realizes such a $\Pi$ deterministically (no
randomness, zero advantage at every $T$; Theorem~\ref{thm:group}), so against a repeatable adversary the
entire design space of trace privacy is the choice of partition, and grouping is its canonical form. The
cost of a partition is set by Theorem~\ref{thm:coverage}; whether some partition hides a target
attribute more cheaply than full coverage is answered negatively in Section~\ref{sec:optpart}.

\begin{theorem}[Static grouping]\label{thm:group}
Under (A4), $\mathrm{Adv} = 0$ on any consistent sequence of group-adjacent pairs, for any number of
observations; with stochastic decoding, $\mathrm{Adv}$ is at most the TV distance between the inputs'
group-label-trace distributions.
\end{theorem}
\begin{IEEEproof}
$O_{l,t} = \beta^{-1}(\beta(R_{l,t}))$ is a deterministic function of the label trace, and TV does not
increase under post-processing.
\end{IEEEproof}

The next result shows that the cost of full coverage is not an artifact of our constructions.

\begin{theorem}[Coverage lower bound]\label{thm:coverage}
Let $\mathcal{M}$ map each $k$-set $R$ of real experts to any distribution over sets $O \supseteq R$
of executed experts, possibly randomized, dependent on $R$, and of variable size, and let
$\bar m(R) = \mathbb{E}[|O| \mid R]$. Then for every $R$,
\[
\max_{R' :\, |R \setminus R'| = 1} \mathrm{TV}\bigl(\mathcal{M}(R), \mathcal{M}(R')\bigr) \;\ge\; 1 - \frac{\bar m(R) - k}{E - k},
\]
with equality for uniform decoys of size $m = \bar m(R)$.
\end{theorem}
\begin{IEEEproof}
Let $R = S \cup \{a\}$ and, for $b \notin R$, $R'_b = S \cup \{b\}$. Every $O$ produced for $R'_b$
contains $b$, so the event $b \notin O$ has probability 0 under $\mathcal{M}(R'_b)$ and $1 -
\Pr[b \in O \mid R]$ under $\mathcal{M}(R)$; hence $\mathrm{TV}(\mathcal{M}(R),\mathcal{M}(R'_b)) \ge 1
- \Pr[b \in O \mid R]$. Maximizing over the $E-k$ choices of $b$ and using that the minimum is at
most the mean, $\max_b \mathrm{TV} \ge 1 - \frac{1}{E-k}\sum_{b \notin R} \Pr[b \in O \mid R] = 1 -
\frac{\bar m(R)-k}{E-k}$. For uniform decoys, $\delta(E,k,m,1) = 1 - \binom{E-k-1}{m-k-1}/\binom{E-k}{m-k}
= 1 - \frac{m-k}{E-k}$ (Lemma~\ref{lem:one}).
\end{IEEEproof}

\begin{corollary}\label{cor:cost}
If every single-expert change of the routing must be indistinguishable up to advantage $\epsilon$,
then every decision executes on average at least $k + (1-\epsilon)(E-k)$ experts, i.e.\ at least
$\epsilon + (1-\epsilon)E/k$ times the expert work of undefended execution.
\end{corollary}

For $\epsilon = 0.1$ this is $7.3\times$ for OLMoE ($E/k{=}8$), $14.5\times$ for Qwen3-30B-A3B
($E/k{=}16$), and $28.9\times$ for DeepSeek-V3 ($E/k{=}32$). A single-expert change is the smallest
change a different input can cause, and the adversary's view of a request contains many decisions,
so the bound applies to every request in which some routing decision differs. It assumes an observer
of the per-decision executed set, the observation model of this paper; an observer of coarser
quantities, such as per-expert load aggregated over a batch of users, is not covered.
\texttt{14\_theory\_checks.py} confirms the bound on randomly generated variable-size mechanisms and
the equality for uniform decoys.

An attribute rarely changes a single decision. The next result shows how the bound compounds over a
request.

\begin{theorem}[Request-level bound]\label{thm:request}
Let $\mathcal{M}$ act independently on each decision, and let the routing of inputs $x, x'$ differ at
the decisions in $S$, where decision $i$ replaces one expert of $R_i(x)$ by $b_i$. Then
$\mathrm{TV}(\mathcal{M}(x),\mathcal{M}(x')) \ge 1 - \prod_{i\in S}\Pr[b_i \in O_i \mid x]$. For
uniform decoys with coverage $q = (m-k)/(E-k)$, $\mathrm{TV} = 1 - q^{|S|}$ exactly.
\end{theorem}
\begin{IEEEproof}
Under $x'$ every $O_i$ contains $b_i$; under $x$ all of them do with probability $\prod_i \Pr[b_i \in
O_i \mid x]$ by independence, which gives the lower bound. For uniform decoys $\Pr[b_i \in O_i] = q$,
and the coupling of Theorem~\ref{thm:ind} with $\delta = 1 - q$ gives the matching upper bound
$1 - (1-\delta)^{|S|} = 1 - q^{|S|}$.
\end{IEEEproof}

\begin{corollary}\label{cor:request}
Keeping the advantage between requests whose routing differs at $s$ decisions below $\epsilon$ with
uniform decoys requires coverage $q \ge (1-\epsilon)^{1/s} \approx 1 - \epsilon/s$.
\end{corollary}

A 32-token request on OLMoE has 512 routing decisions; if an attribute changes even 10 of them, holding
the advantage below $0.1$ needs $q \ge 0.989$, i.e.\ essentially full coverage. This is why every
partial-coverage configuration in Section~\ref{sec:eval} leaves most of the attacker's margin.

Finally, an observer that cannot attribute executed experts to a request learns little. Let each
request $x$ carry a binary attribute $c(x)$ and produce a trace $\tau(x)$ (any per-request observation,
e.g.\ its per-layer expert load), and let the observer see $f(\tau(x), \tau(z_1), \ldots,
\tau(z_{B-1}))$ for a permutation-invariant $f$, e.g.\ the batch's total load.

\begin{theorem}[Batch dilution]\label{thm:batch}
Let the background requests $z_1,\ldots,z_{B-1}$ be drawn independently from a population in which
$\Pr[c = 1] = \pi$, independently of the victim $x$, and let traces be conditionally independent and
identically distributed given the attribute. Then for any $f$ and any attacker,
$\mathrm{TV}\bigl(\mathrm{obs} \mid c(x){=}1,\ \mathrm{obs} \mid c(x){=}0\bigr) \le p_B :=
\max_j \Pr[\mathrm{Bin}(B{-}1,\pi) = j]$, so the accuracy on a balanced victim attribute is at most
$(1+p_B)/2$.
\end{theorem}
\begin{IEEEproof}
Let $N = c(x) + \sum_j c(z_j)$ be the number of attribute-positive requests in the batch. Given
$N = n$, the multiset of the $B$ traces consists of $n$ independent draws from the positive and $B-n$
from the negative trace distribution, whichever request is the victim, so $f$'s output has a
distribution $D_n$ that does not depend on $c(x)$. The observation is therefore the mixture
$\sum_n \Pr[N{=}n \mid c(x)]\, D_n$, and by data processing its TV is at most that of $N$, i.e.\ of
$1 + \mathrm{Bin}(B{-}1,\pi)$ versus $\mathrm{Bin}(B{-}1,\pi)$. For a unimodal distribution with
point masses $p_j$ this is $\frac12\sum_j |p_{j-1} - p_j| = \max_j p_j$.
\end{IEEEproof}

For $\pi = 1/2$ the bound is 68.8\%, 59.8\%, and 55.0\% for $B = 4, 16, 64$, and $p_B \approx
1/\sqrt{2\pi\,\pi(1-\pi)(B-1)}$ in general. It is attained when the attribute determines the trace,
which is nearly the case for medical and coding requests. Every measured batch-observer accuracy in
Table~\ref{tab:weak} lies below it (at most 66.6\%, 57.2\%, and 52.3\%). It does not apply when
background traffic differs systematically from the victim's population.

\begin{corollary}[Injected requests]\label{cor:inject}
If the attacker chooses $c$ of the $B-1$ other requests, by any strategy independent of the victim's
attribute, and the remaining $B-1-c$ satisfy Theorem~\ref{thm:batch}, any attacker's accuracy is at
most $(1+p_{B-c})/2$; for $c = B-1$ the bound is trivial.
\end{corollary}
\begin{IEEEproof}
Condition on the injected requests and their traces, which are independent of $c(x)$. The observation
is then a function of the multiset of the victim's and the $B-1-c$ honest traces together with known
values, so Theorem~\ref{thm:batch} with $B-c$ requests bounds the TV of each conditional, and hence of
the mixture, by $p_{B-c}$.
\end{IEEEproof}
Script 27 checks this on the real-prompt routing: for $B = 16, 64$ and $c$ up to $B-1$, all 72
measured accuracies lie below $(1+p_{B-c})/2$, and accuracy depends only on the number $B-1-c$ of
honest requests.

\section{Model, Training, and Task Details}
\label{app:details}

Models have 4 layers, model dimension 96, 4 heads, and MoE FFNs of hidden size 192; character
vocabularies have 88 (single-genre) or 95 (two-genre) symbols. All are trained from scratch with AdamW
(learning rate $3{\times}10^{-3}$, batch 32, 128-character context) on the first 90\% of at most
200{,}000 characters of \emph{Pride and Prejudice}; the two-genre model trains on 150{,}000 characters
each of \emph{Pride and Prejudice} and \emph{On the Origin of Species}, 50/50 per batch. Steps,
final training loss, and held-out loss (40 windows from the last 10\%): 8 experts, 500 steps, 1.460,
1.492; 32 experts, 180, 2.203, 2.175; 64 experts, 120, 2.398, 2.343; two-genre, 300, 1.896, 1.961.
Labels on a window: \emph{dialogue} if it contains at least two curly quotation marks; \emph{genre} by
source text; \emph{named entity} if it contains ``Darcy''; \emph{topic} if it contains ``fortune'',
``estate'', ``pound'', or ``income''.

\textbf{Attackers.} The mean-pool attacker is an MLP (one hidden layer of 32 ReLU units) on the
$L{\times}E$ window-mean usage vector, trained full-batch with Adam (learning rate $10^{-2}$, weight
decay $10^{-3}$, 200 epochs). The DeepSets attacker applies a two-layer MLP (64 units) to each
position's $L{\times}E$ observed multi-hot vector, averages over positions, and applies a linear
classifier (Adam, $3{\times}10^{-3}$, weight decay $10^{-3}$, 150 epochs). The per-character decoder
of Section~\ref{sec:fail} has 128 hidden units (300 epochs); the GPT-2 proxy decoder has 256 (400
epochs).

\textbf{Real-prompt data.} Each sample is the first 32 tokens of a conversation's first user turn,
tokenized by the attacked model; prompts shorter than 32 tokens are dropped and duplicates of the
32-token prefix removed. WildChat samples are English conversations from shard 0 of WildChat-1M; the
train/test split is the parity of SHA-256 of the hashed IP, so no user appears in both. ChatDoctor
uses the first 20{,}000 patient inputs; CodeAlpaca concatenates instruction and input; Dolly
concatenates instruction and context. Pools hold 450 samples per class and split, except sensitive
content (261--283). Prompt text is never logged.

\textbf{Compute.} Training, attacks, and mechanism experiments: one Apple M5 Max (36\,GB). vLLM
cost: one or two NVIDIA H200, A100 (80\,GB), or H100 NVL GPUs of a university cluster; vLLM 0.30.0,
PyTorch 2.13, CUDA 13.0, CUDA graphs on. Per-seed values are in the released logs.

\section{Perturbation Experiments on Small Models}
\label{app:perturb}

These experiments use the 4-layer character-level models of Appendix~\ref{app:details}.

\textbf{Token reconstruction.} On a fixed-router proxy (GPT-2 states, a random top-2-of-8 router over
12 layers, 10 frequent tokens), an MLP recovers 96.3\% of tokens from the trace (majority 23.0\%);
replacing 20\% of decisions with random ones leaves 74.5--82.9\%.

\textbf{Structured noise.} Sharing one decision across a block of $B$ tokens divides the decision
count by $B$ but forces $B$ tokens through one assignment: held-out loss rises 69.6\% at $B{=}2$ and
above 125\% for $B{\ge}32$, while closing the privacy gap of Section~\ref{sec:dp} needs $B$ up to 458. AR(1)-correlated noise ($\rho$ up to $0.98$, $\sigma{=}1$) leaves both the loss and a per-position
character decoder (83--84\%; 93.5\% clean) unchanged, as such an attacker depends only on the marginal
variance.

\textbf{Targeted and coarse attributes.} Heavy noise on proper-noun-like characters is no better than
uniform $\sigma{=}1$ (named-entity attacker 62--64\%, clean 68.2\%), and a repeated-query attacker that
flags positions changing across six repeats recovers the real set with 99.7\% accuracy. The adaptive
attacker's margins over chance for the four attributes are 27.8, 27.5, 18.2, and 11.3 points; noise
costing up to 29.7\% of the loss removes at most 9.9, and full coverage gives exactly 50.0\% on every
one.

\end{document}